\documentclass[aps,prb,superscriptaddress,amsmath,amssymb,twocolumn,amsfonts,floatfix,longbibliography]{revtex4-2}
\usepackage{mathtools}
\usepackage{braket}
\usepackage[dvipsnames]{xcolor}
\usepackage{float}
\usepackage{subfigure}
\usepackage{upgreek}
\usepackage{pgffor}
\usepackage{silence}
\usepackage[colorlinks=true,linktoc=page,linkcolor=blue,citecolor=magenta,urlcolor=Fuchsia]{hyperref}
\usepackage[normalem]{ulem}
\usepackage{sidecap,tikz}
\usepackage{orcidlink}
\usepackage{makecell}
\usepackage{mathrsfs}
\usepackage{comment}
\usepackage{todonotes}

\newcommand{\beq}{\begin{equation}}
\newcommand{\eeq}{\end{equation}}
\newcommand{\bea}{\begin{eqnarray}}
\newcommand{\eea}{\end{eqnarray}}

\mathchardef\mhyphen="2D

\makeatletter
\newcommand{\setval}[2]{\expandafter\def\csname val@#1\endcsname{#2}}
\DeclareRobustCommand{\val}[1]{%
  \ifcsname val@#1\endcsname
    \csname val@#1\endcsname
  \else
    \mbox{\color{red}\ttfamily\bfseries ??\detokenize{#1}??}%
    \@latex@warning{Undefined data value `\detokenize{#1}'}%
  \fi}
\makeatother

\setval{N_48_1}{1761}
\setval{N_48_2}{4800}
\setval{N_48_3}{17441}
\setval{N_38_1}{2281}
\setval{N_38_2}{4050}
\setval{N_38_3}{8521}
\setval{N_38_4}{15123}

\setval{Wc_Li_48}{88.2}
\setval{Wc_Li_38}{77.2}

\setval{Wc_r_48_A}{12.73}     \setval{Wc_r_48_A_err}{0.06}
\setval{nu_r_48_A}{0.76}      \setval{nu_r_48_A_err}{0.04}
\setval{Wc_r_48_Adag}{12.65}  \setval{Wc_r_48_Adag_err}{0.07}
\setval{nu_r_48_Adag}{0.75}   \setval{nu_r_48_Adag_err}{0.06}
\setval{Wc_r_38_A}{11.97}     \setval{Wc_r_38_A_err}{0.05}
\setval{nu_r_38_A}{0.63}      \setval{nu_r_38_A_err}{0.04}
\setval{Wc_r_38_Adag}{12.08}  \setval{Wc_r_38_Adag_err}{0.08}
\setval{nu_r_38_Adag}{0.71}   \setval{nu_r_38_Adag_err}{0.07}

\setval{Wc_I_48_A}{13.47}     \setval{Wc_I_48_A_err}{0.36}
\setval{gamma_I_48_A}{0.52}   \setval{gamma_I_48_A_err}{0.15}
\setval{Wc_I_48_Adag}{13.33}  \setval{Wc_I_48_Adag_err}{0.23}
\setval{gamma_I_48_Adag}{0.59}\setval{gamma_I_48_Adag_err}{0.06}
\setval{Wc_I_38_A}{12.40}     \setval{Wc_I_38_A_err}{0.14}
\setval{gamma_I_38_A}{0.57}   \setval{gamma_I_38_A_err}{0.06}
\setval{Wc_I_38_Adag}{12.49}  \setval{Wc_I_38_Adag_err}{0.27}
\setval{gamma_I_38_Adag}{0.58}\setval{gamma_I_38_Adag_err}{0.08}

\setval{D_48_A}{0.701}     \setval{D_48_A_err}{0.002}   
\setval{D_48_Adag}{0.810}  \setval{D_48_Adag_err}{0.006}
\setval{D_38_A}{0.848}     \setval{D_38_A_err}{0.010}
\setval{D_38_Adag}{0.828}  \setval{D_38_Adag_err}{0.017}

\setval{gnu_48_A}{0.68}     \setval{gnu_48_A_err}{0.20}
\setval{gnu_48_Adag}{0.79}  \setval{gnu_48_Adag_err}{0.08}
\setval{gnu_38_A}{0.91}     \setval{gnu_38_A_err}{0.09}
\setval{gnu_38_Adag}{0.81}  \setval{gnu_38_Adag_err}{0.12}

\setval{alpha_48_A}{3.46}     \setval{alpha_48_A_err}{0.06}
\setval{beta_48_A}{2.16}      \setval{beta_48_A_err}{0.09}     \setval{Wfit_48_A}{12.75}
\setval{alpha_48_Adag}{3.50}  \setval{alpha_48_Adag_err}{0.06}
\setval{beta_48_Adag}{1.98}   \setval{beta_48_Adag_err}{0.06}  \setval{Wfit_48_Adag}{12.75}
\setval{alpha_38_A}{3.35}     \setval{alpha_38_A_err}{0.05}
\setval{beta_38_A}{2.18}      \setval{beta_38_A_err}{0.10}     \setval{Wfit_38_A}{12.00}
\setval{alpha_38_Adag}{3.48}  \setval{alpha_38_Adag_err}{0.05}
\setval{beta_38_Adag}{1.97}   \setval{beta_38_Adag_err}{0.07}  \setval{Wfit_38_Adag}{12.00}

\setval{Wcross_lo}{11.97}  \setval{Wcross_hi}{12.73}  
\setval{Wfit_lo}{12.00}    \setval{Wfit_hi}{12.75}    
\setval{Wc_lo}{12}         \setval{Wc_hi}{14}         
\setval{Wc_summary}{13}                               

\setval{N_48_1_pbc}{960}   \setval{N_48_2_pbc}{2400}  \setval{N_48_3_pbc}{7680}
\setval{N_38_1_pbc}{1152}  \setval{N_38_2_pbc}{2880}  \setval{N_38_3_pbc}{4608}
\setval{N_38_4_pbc}{7200}
\setval{Wc_r_48_A_pbc}{13.02}     \setval{nu_r_48_A_pbc}{0.68}
\setval{Wc_r_48_Adag_pbc}{13.13}  \setval{nu_r_48_Adag_pbc}{0.66}
\setval{Wc_r_38_A_pbc}{10.68}     \setval{nu_r_38_A_pbc}{0.60}
\setval{Wc_r_38_Adag_pbc}{10.73}  \setval{nu_r_38_Adag_pbc}{0.83}
\setval{Wc_I_48_A_pbc}{12.92}     \setval{gamma_I_48_A_pbc}{0.77}
\setval{Wc_I_48_Adag_pbc}{12.71}  \setval{gamma_I_48_Adag_pbc}{0.85}
\setval{Wc_I_38_A_pbc}{10.99}     \setval{gamma_I_38_A_pbc}{0.57}
\setval{Wc_I_38_Adag_pbc}{11.01}  \setval{gamma_I_38_Adag_pbc}{0.58}
\setval{alpha_38_Adag_pbc}{3.29}  \setval{alpha_38_Adag_pbc_err}{0.07}   
\setval{beta_38_Adag_pbc}{1.62}   \setval{beta_38_Adag_pbc_err}{0.06}
\setval{Wfit_38_Adag_pbc}{10.75}
\setval{alpha_38_A_pbc}{3.37}     \setval{alpha_38_A_pbc_err}{0.05}     
\setval{beta_38_A_pbc}{1.87}      \setval{beta_38_A_pbc_err}{0.08}
\setval{Wfit_38_A_pbc}{10.75}

\setval{Wc_p2_48_A}{13.93}     \setval{Wc_p2_48_A_err}{0.20}
\setval{nu_p2_48_A}{0.62}      \setval{nu_p2_48_A_err}{0.03}
\setval{Wc_p2_48_Adag}{13.78}  \setval{Wc_p2_48_Adag_err}{0.21}
\setval{nu_p2_48_Adag}{0.66}   \setval{nu_p2_48_Adag_err}{0.04}
\setval{Wc_p2_38_A}{13.89}     \setval{Wc_p2_38_A_err}{0.39}
\setval{nu_p2_38_A}{0.80}      \setval{nu_p2_38_A_err}{0.07}
\setval{Wc_p2_38_Adag}{13.95}  \setval{Wc_p2_38_Adag_err}{0.18}
\setval{nu_p2_38_Adag}{0.74}   \setval{nu_p2_38_Adag_err}{0.04}

\setval{Wc_wang_38}{6.2}       \setval{Wc_wang_38_err}{0.3}
\setval{nu_wang_38}{1.00}      \setval{nu_wang_38_err}{0.08}

\begin{document}


\title{Non-Hermitian Anderson Localization on Hyperbolic Lattices}

\author{Akashdeep Karan}
\email{akashdeepk25@iitk.ac.in}
\affiliation{Department of Physics, Indian Institute of Technology Kanpur, Uttar Pradesh 208016, India}

\author{{Sudeep Kumar Ghosh}\,\orcidlink{0000-0002-3646-0629}}
\email{skghosh@iitk.ac.in}
\affiliation{Department of Physics, Indian Institute of Technology Kanpur, Uttar Pradesh 208016, India}

\begin{abstract}
Negative curvature can strongly suppress Anderson localization by reducing the weight of returning paths. Whether this geometric resistance to localization survives in the presence of complex disorder remains an open question. Here, we investigate non-Hermitian Anderson localization on the $\{3,8\}$ and $\{4,8\}$ hyperbolic lattices, considering complex on-site disorder in the symmetry classes AI$^{\dagger}$ and A, with additional random hopping phases in the latter. The mean complex level-spacing ratio exhibits size-independent crossings, while its finite-size scaling, together with that of the inverse participation ratio (IPR), supports continuous localization transitions. An energy-resolved analysis of the spectral statistics and IPR further reveals evidence for a mobility edge in the complex spectrum, separating extended states in the central region of the spectrum from more strongly localized states near the spectral boundary. Remarkably, the critical disorder scale is substantially reduced compared with the corresponding Hermitian hyperbolic systems. We interpret this enhanced localization in terms of resonance dilution: whereas real on-site energies populate a one-dimensional interval, complex energies spread over a two-dimensional region, increasing the typical separation between candidate resonant states and suppressing their hybridization. These results establish hyperbolic lattices subject to non-Hermitian disorder as a setting for exploring how negative curvature and non-Hermitian symmetry shape localization across the complex spectrum.
\end{abstract}
\maketitle

\section{Introduction}
\label{sec:intro}
Disorder-induced localization of waves, known as Anderson localization (AL), is a central paradigm in condensed matter physics~\cite{andersonoriginal,1974PhR....13...93T,LeeRamakrishnan1985,kramer1993localization,Lagendijk2009}. In Hermitian systems, random potentials lead to destructive interference of multiple scattering paths, resulting in exponentially localized eigenstates beyond a critical disorder strength in three dimensions~\cite{mirilinTransition,Slevin2014,Slevin2018}, or for arbitrarily weak disorder in one and two dimensions~\cite{AbrahamsScaling,LeeRamakrishnan1985}. Two developments have recently broadened the scope of this problem. First, gain, loss, or non-reciprocal couplings render the Hamiltonian non-Hermitian (NH)~\cite{HatanoNelson1996,Gong2018,Kawabata2019,Bergholtz2021,KawabataRyu2027}, as naturally happens in photonics, random lasers, and open quantum systems~\cite{Wiersma2008,Konotop2016,ElGanainy2018,Grobe1988}. Second, lattices with constant negative curvature, the hyperbolic lattices~\cite{Kollar2019,Kollar2020,Boettcher2020,Boettcher2022,MaciejkoRayan2021,MaciejkoRayan2022}, have been realized in circuit quantum electrodynamics, electrical circuits, and photonic platforms~\cite{Kollar2019,Lenggenhager2022,ChenH2023,Zhang2022NC,Huang2024NC}. Both ingredients thus appear in experimentally accessible settings, and each changes the conditions under which waves localize.

In the presence of disorder, non-Hermitian (NH) systems exhibit complex spectra and biorthogonal eigenstates, leading to localization properties and critical behavior that can differ markedly from their
Hermitian counterparts~\cite{Ginibre1965,Hamazaki2020,Tzortzakakis2020}. Numerical studies have established that complex disorder can drive genuine Anderson transitions in three-dimensional Euclidean systems 
~\cite{Tzortzakakis2020,Huang2020}, and that non-Hermiticity can modify the critical behavior and spectral statistics of these 
transitions~\cite{Luo2021,Luo2021PRB,Luo2022PRR,KawabataRyu2021}. Independently, hyperbolic lattices exhibit an exponential growth of sites with distance, fundamentally altering quantum interference and transport~\cite{Chen2024,Li2024}. In particular, because the total return probability of diffusive paths in negatively curved spaces is less than unity, the interference processes responsible for localization in two-dimensional Euclidean systems are suppressed~\cite{Kesten1959,CallanWilczek1990,
Curtis2025,Chen2024}. Consequently, hyperbolic lattices support finite-disorder Anderson transitions and mobility edges, interpolating between conventional two-dimensional systems and effectively higher-dimensional or treelike structures
~\cite{AbouChacra1973,MonthusTexier1996,Tikhonov2016,
Chen2024,Li2024,Curtis2025}. These observations raise the question: how does complex disorder modify the geometric resistance to Anderson localization on negatively curved lattices? In particular, how do the suppression of return-path interference by negative curvature and the modified resonant hybridization induced by complex disorder jointly determine localization and its dependence on the non-Hermitian symmetry class?

To address these questions, we investigate Anderson localization on the $\{3,8\}$ and $\{4,8\}$ hyperbolic lattices in the presence of complex on-site disorder, considering the two non-Hermitian symmetry classes AI$^\dagger$ and A. While the AI$^\dagger$ model has real symmetric hopping, the class A model additionally incorporates random hopping phases. Using complex level-spacing statistics, the inverse participation ratio (IPR), and finite-size scaling, we find continuous localization transitions with $W_c\simeq12$--$14$ (in units of the nearest-neighbor hopping amplitude), substantially below the corresponding Hermitian values ~\cite{Chen2024,Li2024}. An energy-resolved analysis of the spectral statistics and IPR further reveals a mobility edge in the complex spectrum, separating extended states near its centre from localized states near the boundary. We attribute the enhanced localization to resonance dilution: complex on-site energies occupy a two-dimensional region in the complex plane, reducing the likelihood of resonant hybridization. Our results demonstrate how complex disorder and non-Hermitian symmetry modify the stability of extended states on negatively curved lattices.

The rest of the paper is organized as follows. In Sec.~\ref{sec:model} we
introduce the hyperbolic lattices, the boundary closures, the non-Hermitian
Anderson model, and its two symmetry classes. Section~\ref{sec:results}
presents the spectral diagnostics, the finite-size scaling analysis, the
critical properties, the mobility edge, and a comparison between the two
boundary closures. We conclude in Sec.~\ref{sec:conclusion}.

\section{\label{sec:model}Non-Hermitian Anderson model on hyperbolic lattices}

Hyperbolic lattices are regular tilings of the two-dimensional hyperbolic plane, which has constant negative curvature, and are labeled by the Schläfli symbol $\{p,q\}$, where $p$ is the number of sides of each polygon and $q$ is the coordination number. For hyperbolic lattices, $p$ and $q$ satisfy $(p-2)(q-2)>4$~\cite{Boettcher2022,Chen2024}, and the corresponding curvature is
$
    K = -\frac{p\pi}{A_{poly}} \left( 1 - \frac{2}{p} - \frac{2}{q} \right),
    \label{eq:curvature}
$
where $A_{poly}$ is the area of the regular $p$-polygon \cite{Boettcher2022,Li2024}.

A key feature of these lattices is the exponential growth of the number of sites with each layer, leading to a finite boundary-to-bulk ratio. As a result, it is difficult to approach the thermodynamic limit in lattices with open boundaries. To eliminate these boundary effects, we use the random regular graph (RRG) closure, randomly connecting the boundary sites while preserving the local connectivity $q$~\cite{Li2024}. We also verify our results against the same lattices with periodic boundary conditions (PBC). Both boundary constructions support a localization transition in the same disorder range, although the extracted critical parameters exhibit some dependence on the boundary prescription and accessible system sizes.

We formulate a non-Hermitian version of the Anderson model on these hyperbolic lattices using the tight binding Hamiltonian,
\begin{equation}
  H \;=\; -\!\sum_{\langle i,j\rangle}\! t\,e^{\,2\pi i\,\theta_{ij}}\,
            c_i^{\dagger}c_j
        \;+\; \sum_{i}\varepsilon_i\,c_i^{\dagger}c_i,
        \qquad \theta_{ji}=-\theta_{ij},
  \label{eq:H}
\end{equation}
where $t$ is the nearest-neighbor hopping. Throughout the rest of the paper we set 
t=1, measuring all energies and disorder strengths in units of 
$t$ (so that 
$W$ denotes the dimensionless ratio 
$W/t$)
Non-Hermiticity is encoded in complex on-site potentials
$
  \varepsilon_i \;=\; w_i^{R} + i\,w_i^{I}$ where, $
  w_i^{R},\,w_i^{I}\;\sim\;\mathcal{U}\!\left[-\tfrac{W}{2},\tfrac{W}{2}\right],
  \label{eq:disorder}
$
drawn independently and uniformly, so that $W$ measures the total
disorder strength. The phase factor $\theta_{ij}$ controls the transposition symmetry, and
we consider two complementary cases. For $\theta_{ij}=0$,
 the Hamiltonian satisfies $H^T=H$ while generally $H^\dagger\neq H$ due to the complex onsite potentials. We refer to this as Class AI$^\dagger$~\cite{Kawabata2019,Hamazaki2020,Luo2021}. This symmetry is preserved for every disorder realization because the onsite potentials are diagonal and therefore invariant under transposition, whereas conventional time-reversal symmetry is generically broken by the imaginary onsite disorder, for which $H^*\neq H$. In contrast, when each $\theta_{ij}$ is drawn independently and
uniformly from $[0,1)$ for every bond, the transposition symmetry is
generically broken, $H^T\neq H$, and no antiunitary or
transposition-type symmetry remains. This case therefore belongs to the
non-Hermitian Class A~\cite{Kawabata2019}.

In hyperbolic lattices with non-Hermitian disorder, two competing mechanisms act simultaneously. Negative curvature works against localization. A random
walker on a hyperbolic lattice is not guaranteed to return to its
starting point, so the self-returning paths whose interference
localizes all states in two-dimensional Euclidean systems carry only
finite weight~\cite{Polya1921,Kesten1959,Chen2024,Curtis2025}. In addition, the number of
sites within a given distance grows exponentially, similar to Bethe
lattice \cite{AbouChacra1973,MonthusTexier1996}, giving each state many partners to hybridize with.
Consequently, Hermitian hyperbolic lattices localize only at large
critical disorder, $W_c\approx\val{Wc_Li_48}$ and $\val{Wc_Li_38}$
on the RRG-closed $\{4,8\}$ and $\{3,8\}$ lattices,
respectively~\cite{Li2024}. Non-Hermitian disorder
pushes in the opposite direction. Localization is controlled by resonant
pairs of states, $|E_n-E_m|\lesssim t_{nm}$, where $t_{nm}$ is the effective
hopping between them. For the $N_R$ states within a distance $R$ of a given
state, real on-site energies spread over an interval of width $W$, so the
typical level spacing is $\Delta_R^{\rm H}\sim W/N_R$. Complex on-site
energies instead fill a region of area $\sim W^2$ in the complex plane,
which gives
$
  \Delta_R^{\rm NH}\sim \frac{W}{\sqrt{N_R}} .
$
The spacing therefore decreases much more slowly with $N_R$ than in the
Hermitian case, resonances between distant sites become rarer, and
hybridization is suppressed, which favors
localization~\cite{Huang2020,tomasi2023}. This effect is partly offset by
``bad'' resonances, in which hybridized levels attract rather than
repel, but the net result is a lower critical disorder, as found on
Euclidean lattices~\cite{Huang2020,Luo2021,tomasi2023}. The transition
on non-Hermitian hyperbolic lattices thus results from a competition
between geometric enhancement of connectivity and spectral dilution.
Our numerical results show that the latter remains effective on
hyperbolic lattices, where localization sets in at substantially
weaker disorder than in their Hermitian counterparts.

\begin{figure*}[!ht]
    \centering
    \includegraphics[width=\textwidth]{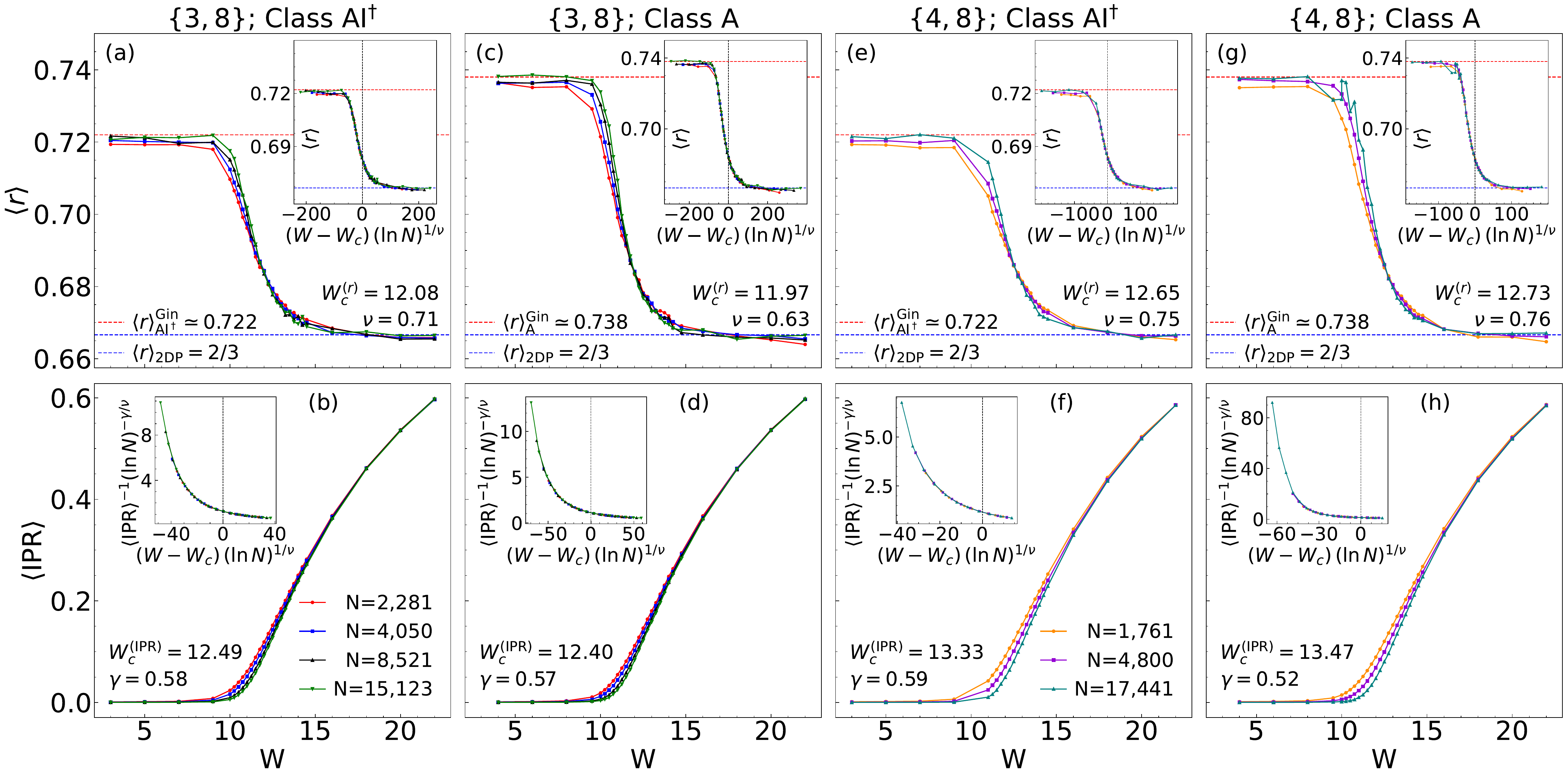}
    \caption{\textbf{Spectral statistics and finite-size scaling on RRG-closed
hyperbolic lattices.} Panels (a,b) show $\{3,8\}$; Class AI$^\dagger$, (c,d)
$\{3,8\}$; Class A, (e,f) $\{4,8\}$; Class AI$^\dagger$, and (g,h) $\{4,8\}$; Class A. \textbf{Top row :} Disorder-averaged complex level-spacing ratio
$\langle r\rangle$ versus $W$, which decreases from the Ginibre value of
each class to the 2D Poisson value $2/3$; the curves for different sizes
cross near the transition. The insets show the collapse versus
$(W-W_c)(\ln N)^{1/\nu}$, with the fitted $W_c^{(r)}$ and $\nu$ mentioned below the inset.
\textbf{Bottom row :} $\langle\mathrm{IPR}\rangle$ versus $W$. The insets show the
collapse of $\langle\mathrm{IPR}\rangle^{-1}(\ln N)^{-\gamma/\nu}$, with the
fitted $W_c^{(\mathrm{IPR})}$ and $\gamma$ mentioned below the inset. System sizes are listed in (b)
for $\{3,8\}$ and in (f) for $\{4,8\}$, and the vertical dashed lines in
the insets mark $W=W_c$.}
    \label{fig:FSS}
\end{figure*}

\section{Results}
\label{sec:results}
\subsection{Spectral diagnostics in the complex plane}
\label{ssec:diagnostics}

The eigenvalues $\{E_n\}_{n=1}^{N}$ of $H$ are
generically complex and fill a two-dimensional region of the complex plane,
so level-spacing statistics defined on the real axis do not apply. We therefore use
diagnostics designed for complex spectra~\cite{Grobe1988,Sa2020,Hamazaki2020,Huang2020,Luo2021}.

\paragraph*{Complex level-spacing ratio.}
For each eigenvalue $E_n$, we define its nearest and next-nearest
neighbors $E_n^{\rm NN},E_n^{\rm NNN}$ in $\mathbb{C}$ and the
dimensionless ratio
\begin{equation}
  z_n \;=\; \frac{E_n^{\rm NN}-E_n}{E_n^{\rm NNN}-E_n}\in\mathbb{C},
  \qquad r_n=|z_n|.
  \label{eq:CSR}
\end{equation}
The disorder average $\langle r\rangle$ takes universal values in the
delocalized and localized limits~\cite{Ginibre1965,Sa2020,Hamazaki2020,Luo2021}:
\begin{equation}
  \langle r\rangle \;\longrightarrow\;
  \begin{cases}
    \langle r\rangle_{\rm A}^{\rm Gin} \;\simeq\;0.738,
       & \text{Class A, delocalized},\\[2pt]
    \langle r\rangle_{\rm AI^{\dagger}}^{\rm Gin}\!\simeq\!0.722,
       & \text{Class AI}^{\dagger},\text{ delocalized},\\[2pt]
    \langle r\rangle_{\rm 2DP} = 2/3,
       & \text{localized (2D Poisson)}.
  \end{cases}
  \label{eq:r_limits}
\end{equation}

The top row of Fig.~\ref{fig:FSS} shows $\langle r\rangle$ for four
system sizes on $\{3,8\}$, $N=\val{N_38_1}$, $\val{N_38_2}$,
$\val{N_38_3}$, and $\val{N_38_4}$, and three on $\{4,8\}$,
$N=\val{N_48_1}$, $\val{N_48_2}$, and $\val{N_48_3}$. In all cases
$\langle r\rangle$ falls from the Ginibre value of the respective class at
weak disorder to $2/3$ at strong disorder, as on the 3D cubic
lattice~\cite{Luo2021}. For a finite system the change between these limits is a smooth crossover, which
sharpens as $N$ increases. At the critical point the system is scale
invariant, so $\langle r\rangle$ takes a size-independent value there and the
curves for different $N$ cross. We observe such a crossing on both lattices
and in both symmetry classes, at $W \simeq \val{Wcross_lo}$--$\val{Wcross_hi}$
depending on the lattice and class, which signals an Anderson localization
transition.

\paragraph*{Inverse participation ratio.}
The second diagnostic is the inverse participation ratio (IPR). Because
$H$ is non-Hermitian, each eigenvalue has a right and a left eigenvector,
$H|\psi_m^R\rangle=E_m|\psi_m^R\rangle$ and
$H^\dagger|\psi_m^L\rangle=E_m^*|\psi_m^L\rangle$. We use the right
eigenvector, normalized as $\sum_j|\psi^R_{mj}|^2=1$, and define
$\text{IPR}=\sum_j|\psi^R_{mj}|^4$. Extended states have
$\langle\text{IPR}\rangle\sim 1/N$, whereas localized states have
$\langle\text{IPR}\rangle=\mathcal{O}(1)$. The IPR curves (bottom row of
Fig.~\ref{fig:FSS}) rise in the same disorder range as the drop in
$\langle r\rangle$, from $\langle{\rm IPR}\rangle \sim 0$ in the extended
phase to $\langle{\rm IPR}\rangle \sim 0.6$ at the strongest disorder
studied, which gives independent evidence for localization.

\subsection{Finite-size scaling}
\label{ssec:fss}

To determine the localization transition more accurately, we perform
finite-size scaling (FSS) of both the complex spacing ratio $\langle r\rangle$
and the inverse participation ratio (IPR) in the critical disorder
region. Since the number of sites grows exponentially with distance, the linear
extent of a hyperbolic lattice grows only as $\ln N$; we therefore use the
effective linear dimension $L=\ln N$~\cite{Chen2024, Li2024}.

For the spacing-ratio analysis we assume the one-parameter scaling form
$\langle r\rangle=f\bigl[(W-W_c)L^{1/\nu}\bigr]$, where $W_c$ is the
critical disorder strength and $\nu$ is the correlation-length exponent.
As shown in Fig.~\ref{fig:FSS}, the data for all system sizes
collapse onto a single scaling curve. On the $\{3,8\}$ lattice the
optimal collapses give $W_c^{(r)}=\val{Wc_r_38_Adag}\pm\val{Wc_r_38_Adag_err}$ with
$\nu=\val{nu_r_38_Adag}\pm\val{nu_r_38_Adag_err}$ for Class AI$^\dagger$ and
$W_c^{(r)}=\val{Wc_r_38_A}\pm\val{Wc_r_38_A_err}$ with $\nu=\val{nu_r_38_A}\pm\val{nu_r_38_A_err}$ for Class A. On the
$\{4,8\}$ lattice we find $W_c^{(r)}=\val{Wc_r_48_Adag}\pm\val{Wc_r_48_Adag_err}$ with
$\nu=\val{nu_r_48_Adag}\pm\val{nu_r_48_Adag_err}$ for Class AI$^\dagger$ and
$W_c^{(r)}=\val{Wc_r_48_A}\pm\val{Wc_r_48_A_err}$ with $\nu=\val{nu_r_48_A}\pm\val{nu_r_48_A_err}$ for Class A.

\begin{figure}[!b]
    \centering
    \includegraphics[width=\linewidth]{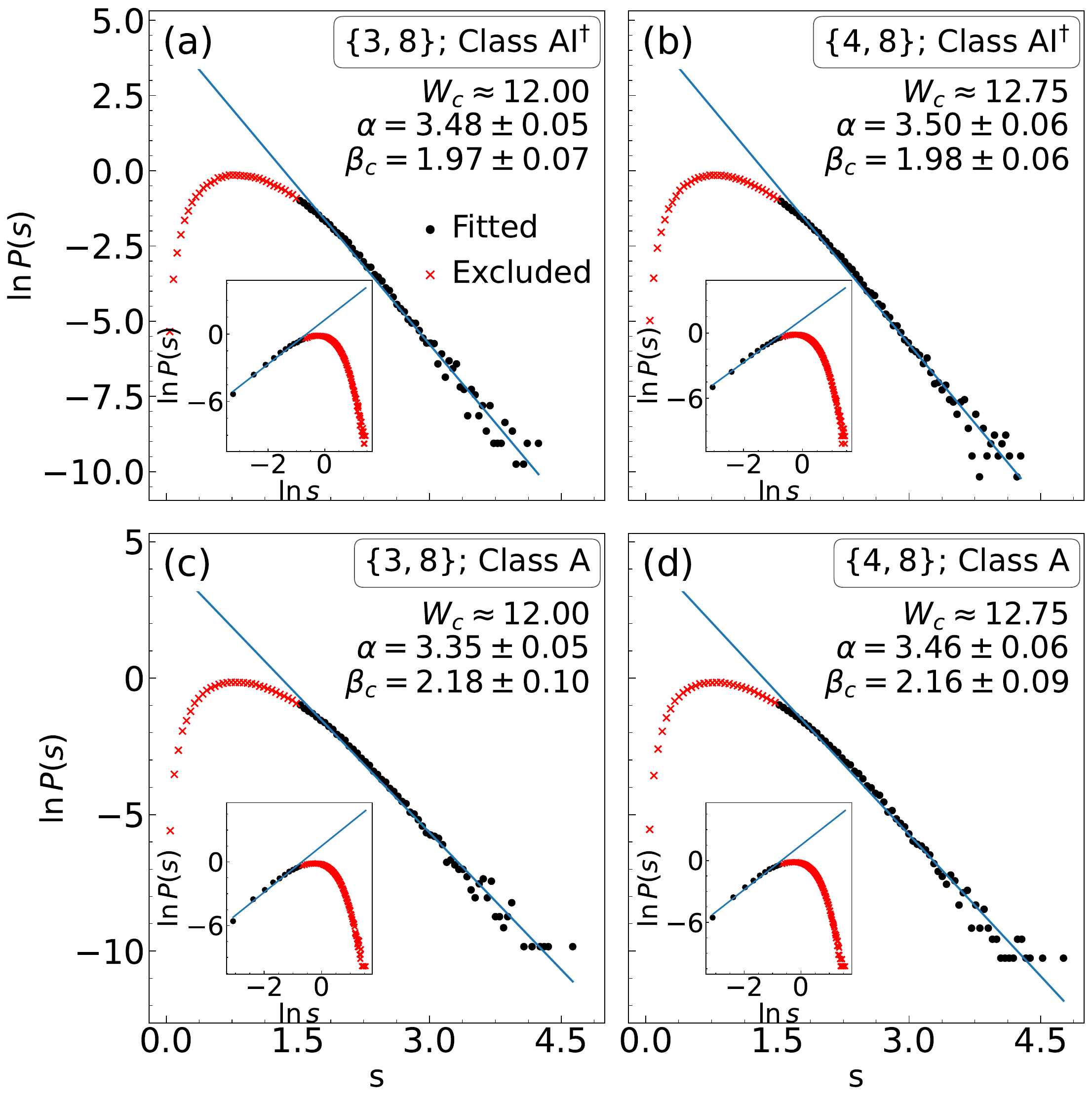}
    \caption{\textbf{Level-spacing distributions $P(s)$ near the critical
disorder.} (a)~$\{3,8\}$; Class AI$^\dagger$, (b)~$\{4,8\}$; Class AI$^\dagger$,
(c)~$\{3,8\}$; Class A, and (d)~$\{4,8\}$; Class A, at $W\approx\val{Wfit_38_Adag}$
on $\{3,8\}$ and $W\approx\val{Wfit_48_Adag}$ on $\{4,8\}$. The large-$s$
tail decays as $P(s)\propto e^{-\alpha s}$ (blue lines), and the
small-$s$ part follows $P(s)\propto s^{\beta_c}$ (insets). The fits give
$(\alpha,\beta_c)=$
(a)~$(\val{alpha_38_Adag}\pm\val{alpha_38_Adag_err},\,\val{beta_38_Adag}\pm\val{beta_38_Adag_err})$,
(b)~$(\val{alpha_48_Adag}\pm\val{alpha_48_Adag_err},\,\val{beta_48_Adag}\pm\val{beta_48_Adag_err})$,
(c)~$(\val{alpha_38_A}\pm\val{alpha_38_A_err},\,\val{beta_38_A}\pm\val{beta_38_A_err})$, and
(d)~$(\val{alpha_48_A}\pm\val{alpha_48_A_err},\,\val{beta_48_A}\pm\val{beta_48_A_err})$.
Red points are excluded from the fits.}
    \label{fig: level spacing}
\end{figure}

To independently verify the transition, we analyze the scaling of the
inverse participation ratio through
$\langle\mathrm{IPR}\rangle^{-1}L^{-\gamma/\nu}=g\bigl[(W-W_c)L^{1/\nu}\bigr]$,
where $\gamma$ is the critical exponent associated with the IPR. The
resulting collapses, shown in the insets of the bottom row of
Fig.~\ref{fig:FSS}, give $W_c^{(\mathrm{IPR})}=\val{Wc_I_38_Adag}\pm\val{Wc_I_38_Adag_err}$ with
$\gamma=\val{gamma_I_38_Adag}\pm\val{gamma_I_38_Adag_err}$ for Class AI$^\dagger$ and
$W_c^{(\mathrm{IPR})}=\val{Wc_I_38_A}\pm\val{Wc_I_38_A_err}$ with $\gamma=\val{gamma_I_38_A}\pm\val{gamma_I_38_A_err}$
for Class A on the $\{3,8\}$ lattice, and
$W_c^{(\mathrm{IPR})}=\val{Wc_I_48_Adag}\pm\val{Wc_I_48_Adag_err}$ with
$\gamma=\val{gamma_I_48_Adag}\pm\val{gamma_I_48_Adag_err}$ for Class AI$^\dagger$ and
$W_c^{(\mathrm{IPR})}=\val{Wc_I_48_A}\pm\val{Wc_I_48_A_err}$ with $\gamma=\val{gamma_I_48_A}\pm\val{gamma_I_48_A_err}$
for Class A on the $\{4,8\}$ lattice. The quoted uncertainties are statistical errors from a bootstrap
over disorder realizations.

The spacing-ratio and IPR analyses consistently identify a localization
transition in the same disorder regime, $W_c\simeq\val{Wc_lo}$--$\val{Wc_hi}$,
for both lattices and both non-Hermitian symmetry classes. The excellent scaling collapse
demonstrates the existence of a continuous localization transition on
hyperbolic lattices. This critical disorder is significantly smaller
than the Hermitian values on the same lattices, $W_c\approx\val{Wc_Li_38}$ on $\{3,8\}$
and $\val{Wc_Li_48}$ on $\{4,8\}$~\cite{Li2024}, which supports the resonance-dilution
argument of Sec.~\ref{sec:model}: the two-dimensional spreading of complex on-site energies
suppresses resonant pairs and favors localization, even as negative
curvature continues to suppress self-returning
paths~\cite{Chen2024,Curtis2025}.

The critical exponents obtained from these collapses,
$\nu \approx \val{nu_r_38_A}$--$\val{nu_r_38_Adag}$ and
$\gamma \approx \val{gamma_I_38_A}$--$\val{gamma_I_38_Adag}$ on $\{3,8\}$
and $\nu \approx \val{nu_r_48_Adag}$--$\val{nu_r_48_A}$ and
$\gamma \approx \val{gamma_I_48_A}$--$\val{gamma_I_48_Adag}$ on $\{4,8\}$, are distinct both from the
Hermitian hyperbolic exponents ($\nu \approx 0.95$--$1.02$~\cite{Li2024})
and from those of the same non-Hermitian symmetry classes on the 3D cubic
lattice ($\nu \approx 0.99$ and $1.09$ for Class AI$^\dagger$ and Class A,
respectively~\cite{Luo2021}).

\begin{figure}[!b]
    \centering
    \includegraphics[width=\linewidth]{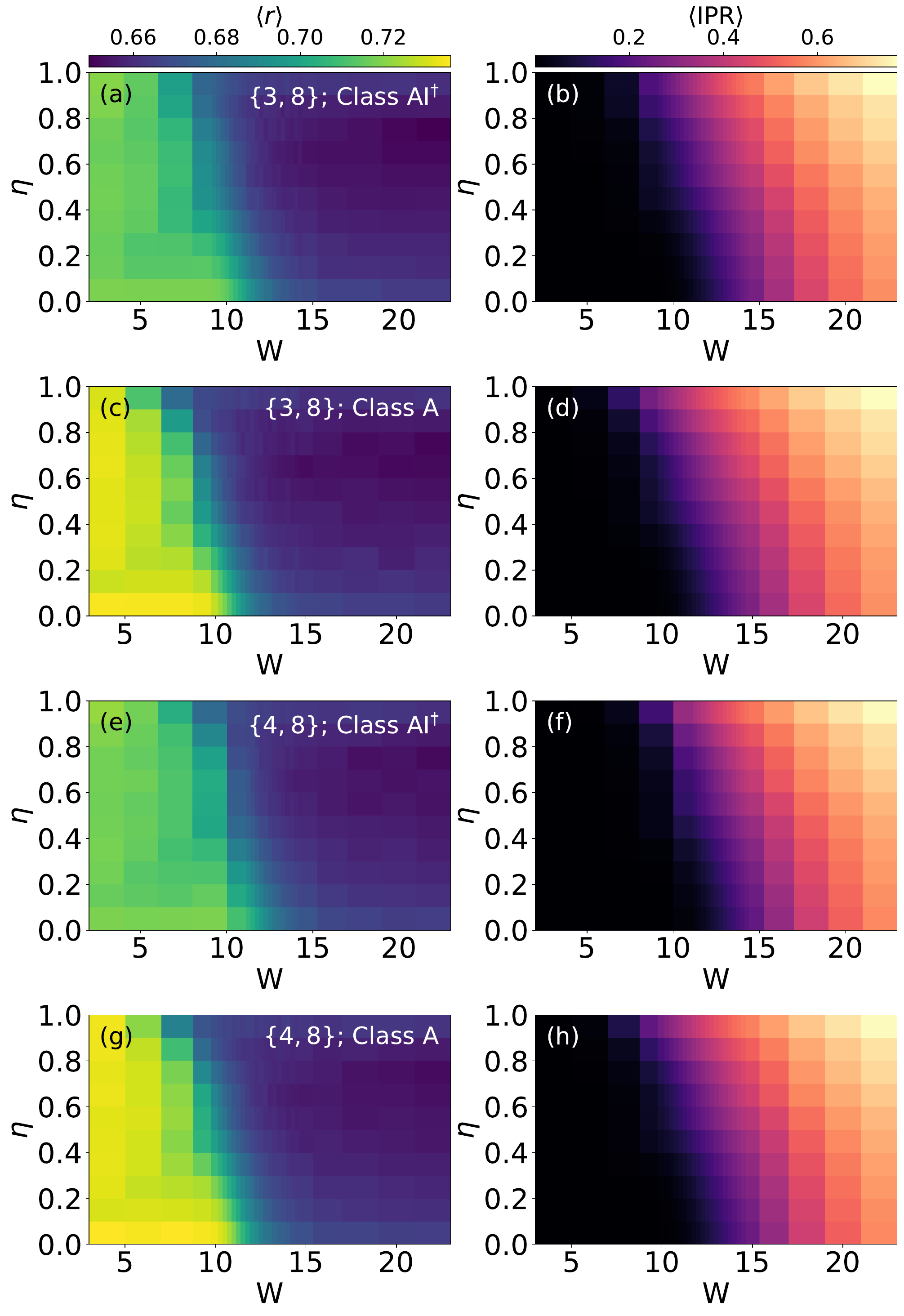}
    \caption{\textbf{Mobility edge in the complex spectrum.} Disorder-averaged
$\langle r\rangle$ (left) and $\langle\mathrm{IPR}\rangle$ (right) in ten
equal-count segments of the rescaled energy $\eta=C(|E|)/N$ versus $W$,
for $\{3,8\}$; Class AI$^\dagger$ (a,b), $\{3,8\}$; Class A (c,d), $\{4,8\}$; Class AI$^\dagger$ (e,f), and $\{4,8\}$; Class A (g,h), with
$N=\val{N_38_2}$ and $\val{N_48_2}$. States near $\eta\approx0$ keep
delocalized level-spacing statistics and a small IPR up to the critical disorder,
whereas states near the spectral edge localize at weaker disorder.}
    \label{fig: 4_8_mobility}
\end{figure}



\subsection{Critical properties}
\label{ssec:critical}

\paragraph*{Fractal dimension.}
At the transition, eigenstates are neither extended nor localized but
fractal, so that the IPR decays with system size as
$\langle\mathrm{IPR}\rangle\propto L^{-D}$ with a fractal dimension
$D$~\cite{mirilinTransition}. Using $L=\ln N$, we extract $D$ from the
slope of $\ln(1/\langle\mathrm{IPR}\rangle)$ versus $\ln(\ln N)$ at the
grid point nearest to $W_c^{(\mathrm{IPR})}$. This gives
$D=\val{D_38_Adag}\pm\val{D_38_Adag_err}$ for Class AI$^\dagger$ and
$D=\val{D_38_A}\pm\val{D_38_A_err}$ for Class A on $\{3,8\}$, and
$D=\val{D_48_Adag}\pm\val{D_48_Adag_err}$ and
$D=\val{D_48_A}\pm\val{D_48_A_err}$ on $\{4,8\}$. These values are
close to the ratio $\gamma/\nu$ from the FSS, with differences of at most
about $0.07$, which indicates that the two fits are broadly consistent.
All four values exceed the fractal dimension $D\approx0.3$ found for
the Hermitian transition on the same lattices~\cite{Li2024}.



\paragraph*{Critical level-spacing distribution.}
To further characterize the critical regime, we examine the complex
level-spacing distribution $P(s)$ at the critical disorder
(Fig.~\ref{fig: level spacing}). Here $s_n=|E_n^{\rm NN}-E_n|$ is the
distance to the nearest neighbor in the complex plane, computed for the
$25\%$ of eigenvalues with the smallest $|E|$, as in the finite-size
scaling, and rescaled to unit mean in each realization, without
unfolding. At criticality, $P(s)$ shows power-law
level repulsion, $P(s)\sim s^{\beta_c}$, at small spacings ($s\ll 1$),
followed by an exponential tail, $P(s)\sim e^{-\alpha s}$, at large
spacings ($s\gg 1$), as at Hermitian Anderson
transitions~\cite{Shklovskii1993,Zharekeshev1995,Batsch1996} and at the
non-Hermitian transitions in three dimensions~\cite{Luo2021}. Fitting the numerical data for $s<0.5$ and $s>1.5$,
respectively, near the crossing point
($W \simeq \val{Wfit_lo}$--$\val{Wfit_hi}$) yields
$\beta_c=\val{beta_38_Adag}\pm\val{beta_38_Adag_err}$ and $\alpha=\val{alpha_38_Adag}\pm\val{alpha_38_Adag_err}$
for Class AI$^\dagger$ and $\beta_c=\val{beta_38_A}\pm\val{beta_38_A_err}$ and
$\alpha=\val{alpha_38_A}\pm\val{alpha_38_A_err}$ for Class A on the $\{3,8\}$ lattice.
On the $\{4,8\}$ lattice we obtain $\beta_c=\val{beta_48_Adag}\pm\val{beta_48_Adag_err}$ and
$\alpha=\val{alpha_48_Adag}\pm\val{alpha_48_Adag_err}$ for Class AI$^\dagger$, and
$\beta_c=\val{beta_48_A}\pm\val{beta_48_A_err}$ and $\alpha=\val{alpha_48_A}\pm\val{alpha_48_A_err}$ for
Class A. As in 3D, $\beta_c$
is larger for Class A than for Class AI$^\dagger$ on both lattices, whereas $\alpha$ depends
only weakly on the class (it agrees within errors on $\{4,8\}$ and differs by about $4\%$ on $\{3,8\}$), so the symmetry class enters mainly through the small-spacing level repulsion. The critical repulsion exponent
remains below the cubic repulsion of the delocalized
phase~\cite{Hamazaki2020,KawabataRyu2027}, and both exponents are
clearly smaller than their 3D counterparts, $\alpha=5.0$ and $4.5$ and
$\beta_c=2.6$ and $2.9$ for classes AI$^\dagger$ and A,
respectively~\cite{Luo2021}.



\subsection{Mobility edges}
\label{ssec:mobility}
A mobility edge appears as an extended central
region of the spectrum flanked by localized states. To look for it in the
complex spectrum, we follow Ref.~\cite{Li2024} and rescale the spectrum as
$\eta=C(|E|)/N$, where $C(|E|)$ is the number of eigenvalues with
modulus below $|E|$, and divide it into 10 segments, each containing an
equal number of states. We compute $\langle r\rangle$ and
$\langle\mathrm{IPR}\rangle$ separately in each segment, averaging over
the states within it and over disorder realizations
(Fig.~\ref{fig: 4_8_mobility}), for $N=\val{N_38_2}$ on $\{3,8\}$ and
$N=\val{N_48_2}$ on $\{4,8\}$. For both lattices and both symmetry
classes, states near the center ($\eta\approx0$) remain extended up to
the Anderson transition, while states in the outer segments are more
localized at every disorder strength. The IPR-resolved complex spectrum shows the same behavior, with localization
setting in at the boundary of the spectrum. These results provide
evidence for a mobility edge in the non-Hermitian Anderson model on
hyperbolic lattices for both symmetry classes. This agrees with the
observation that eigenstates near the border of the complex spectrum are
more localized than those near its center~\cite{Tzortzakakis2020,Huang2020},
and with the mobility edges reported on Hermitian hyperbolic
lattices~\cite{Li2024}.

\begin{figure*}[!t]
    \centering
    \includegraphics[width=\linewidth]{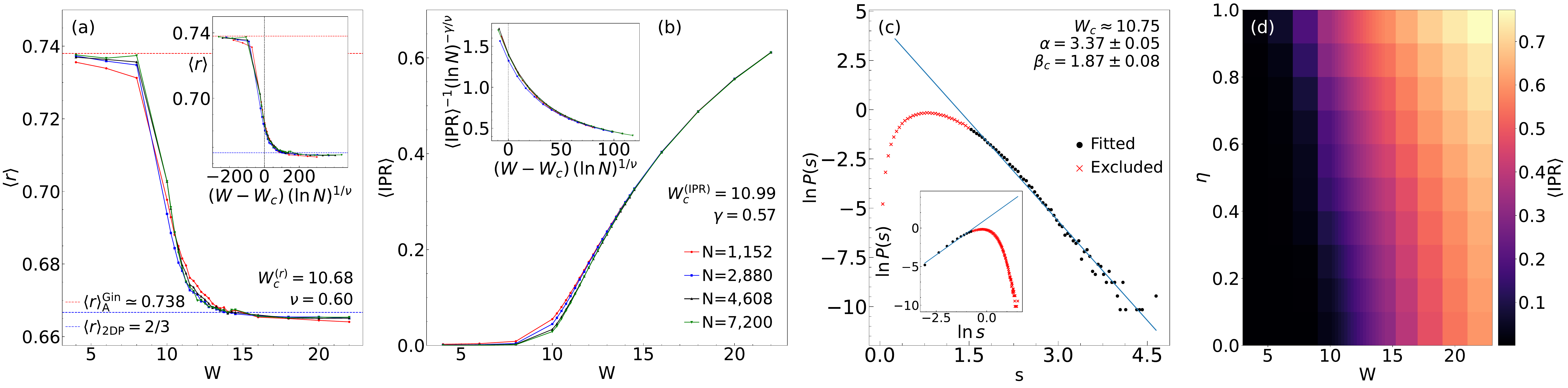}
    \caption{\textbf{Spectral diagnostics for $\{3,8\}$; Class A with
periodic boundary conditions.}
(a)~$\langle r\rangle$ and (b)~$\langle\mathrm{IPR}\rangle$ versus $W$
for the system sizes listed in (b). Insets: scaling collapses of  (a)~$\langle r\rangle$ and (b)~$\langle\mathrm{IPR}\rangle$ data, giving $W_c^{(r)}=\val{Wc_r_38_A_pbc}$,
$\nu=\val{nu_r_38_A_pbc}$ and $W_c^{(\mathrm{IPR})}=\val{Wc_I_38_A_pbc}$,
$\gamma=\val{gamma_I_38_A_pbc}$; dashed lines mark $W=W_c$.
(c)~$P(s)$ at $W\approx\val{Wfit_38_A_pbc}$, with an exponential tail
$e^{-\alpha s}$ (blue line) and small-$s$ repulsion $s^{\beta_c}$ (inset),
giving $\alpha=\val{alpha_38_A_pbc}\pm\val{alpha_38_A_pbc_err}$ and
$\beta_c=\val{beta_38_A_pbc}\pm\val{beta_38_A_pbc_err}$; red points are
excluded from the fits.
(d)~$\langle\mathrm{IPR}\rangle$ versus $W$ in ten equal-count segments
of $\eta=C(|E|)/N$; segments at large $\eta$ localize first.}
    \label{fig:pbc-rrg}
\end{figure*}

\subsection{Comparison with periodic boundary conditions}
\label{ssec:pbc}

To test the sensitivity to the boundary
treatment, we repeated the analysis on PBC clusters constructed following
Ref.~\cite{Chen2024}. Figure~\ref{fig:pbc-rrg}
shows all four diagnostics for $\{3,8\}$; Class A with PBC. The
$\langle r\rangle$ curves cross and collapse with
$W_c^{(r)}=\val{Wc_r_38_A_pbc}$ and $\nu=\val{nu_r_38_A_pbc}$, and the
IPR collapse gives $W_c^{(\mathrm{IPR})}=\val{Wc_I_38_A_pbc}$ with
$\gamma=\val{gamma_I_38_A_pbc}$, the same $\gamma$ as for the RRG
closure. Near the crossing, $P(s)$ again shows power-law repulsion at small
$s$ and an exponential tail, with $\alpha=\val{alpha_38_A_pbc}\pm\val{alpha_38_A_pbc_err}$
and $\beta_c=\val{beta_38_A_pbc}\pm\val{beta_38_A_pbc_err}$ at
$W\approx\val{Wfit_38_A_pbc}$, compared with
$\val{alpha_38_A}\pm\val{alpha_38_A_err}$ and
$\val{beta_38_A}\pm\val{beta_38_A_err}$ for RRG at
$W\approx\val{Wfit_38_A}$, both from the central $25\%$ of the spectrum.
The tail coefficient $\alpha$ is unchanged within errors, whereas the
repulsion exponent $\beta_c$ is smaller with PBC. Part of this shift reflects
the different disorder at which $P(s)$ is taken, but it suggests that the
small-spacing statistics are more sensitive to the boundary and to finite
size than the averaged diagnostics. The energy-resolved
IPR in Fig.~\ref{fig:pbc-rrg}(d) shows the same trend as
Fig.~\ref{fig: 4_8_mobility}, with states at large $\eta$ localizing first.

On $\{4,8\}$ the two closures give nearly the same transition, PBC
$W_c^{(r)}=\val{Wc_r_48_Adag_pbc}$ and $\val{Wc_r_48_A_pbc}$ for Classes
AI$^\dagger$ and A, against $\val{Wc_r_48_Adag}$ and $\val{Wc_r_48_A}$ for
RRG. On $\{3,8\}$ the PBC transition lies lower,
$W_c^{(r)}\approx\val{Wc_r_38_A_pbc}$--$\val{Wc_r_38_Adag_pbc}$. The PBC
clusters are smaller ($N\le\val{N_38_4_pbc}$ on $\{3,8\}$, against
$N\le\val{N_38_4}$ for RRG), and their crossing lies close to the lower end
of the densely sampled disorder range, so this shift and the larger
scatter of the PBC exponents are likely
finite-size effects. Both boundary constructions consistently support a
localization transition in the same disorder regime, $W_c\sim10$--$13$,
although quantitative differences in the extracted critical parameters
remain, particularly for the smaller PBC clusters on $\{3,8\}$.

\section{Conclusion}
\label{sec:conclusion}
Hyperbolic lattices are known to resist Anderson localization because their negative curvature suppresses quantum interference~\cite{Chen2024,Li2024,Curtis2025}. Our results show that this robustness is strongly modified when the disorder becomes non-Hermitian. For both the $\{3,8\}$ and $\{4,8\}$ lattices, and in the symmetry classes AI$^\dagger$ and A, we establish continuous localization transitions at critical disorder strengths $W_c \simeq 12$--$14$, much smaller than in their Hermitian counterparts. The persistence of this behaviour under different boundary closures, together with consistent signatures from spectral statistics and eigenstate participation ratios, establishes that the transitions are not artifacts of a particular boundary construction. We further find evidence for a mobility edge in the complex spectrum, with states in the central region remaining extended over a broader disorder range than those closer to the spectral boundaries. The extracted critical exponents, fractal dimensions, and critical level-spacing statistics provide further characterization of these transitions and suggest differences from both Hermitian hyperbolic systems and Euclidean non-Hermitian Anderson transitions.

An important direction for future work is to understand how this interplay depends on curvature and coordination number, beyond the fixed $q=8$ studied here, and on the form of non-Hermiticity. Examples include non-reciprocal hopping, which can introduce point-gap topology and the skin effect~\cite{HatanoNelson1996,Gong2018}, and spatially structured gain and loss. Such studies could establish whether the critical behaviour found here extends across different geometries and symmetry classes, or whether further localization regimes emerge. Hyperbolic lattices realized in electrical circuits and photonic platforms~\cite{Lenggenhager2022,ChenH2023,Huang2024NC} could provide routes to testing our predictions through spectral and spatially resolved measurements. More broadly, our findings identify negatively curved lattices subject to non-Hermitian disorder as a setting for exploring how geometry and non-Hermiticity jointly shape disorder-driven localization beyond Euclidean systems.

\emph{Note added.} During the preparation of this manuscript, we became aware of a related preprint in Ref.~\cite{Wang2026geometric}, which reports continuous localization transitions for an AI$^\dagger$ model on hyperbolic-like graphs. While the lattice constructions and numerical approaches differ, our work additionally investigates both AI$^\dagger$ and A symmetry classes, complex level-spacing statistics, and energy-resolved localization, providing evidence for a mobility edge in the complex spectrum.

\begin{acknowledgments}
We acknowledge the National Supercomputing Mission (NSM) for providing computing resources of ``PARAM Sanganak'' at IIT Kanpur, which is implemented by C-DAC and supported by MeitY and DST, Government of India. We also utilized the \textit{Andromeda} server at IIT Kanpur for numerical calculations.
\end{acknowledgments}

\bibliography{NH2}

\end{document}